\documentclass[%
print,
 amsmath,amssymb,
 aps,
]{revtex4}

\usepackage[sc]{mathpazo}
\usepackage{graphicx}
\usepackage{dcolumn}
\usepackage{bm}
\usepackage{dsfont}
\usepackage[landscape,papersize={297.1mm,210mm},left=1.9cm,right=1.6cm,top=2.7cm,bottom=2.8cm]{geometry}
\usepackage[                   
            pdfstartview=FitH,
            colorlinks, 
            pdfborder=001,   
            linkcolor=blue,
            anchorcolor=blue,
            citecolor=blue,
            urlcolor=blue
            ]{hyperref}
\usepackage{amsthm}
\makeatletter

\newcommand{\Rmnum}[1]{\expandafter\@slowromancap\romannumeral #1@}
\makeatother

\begin{document}
\title{The success probability of quantum teleportation based on the elegant joint measurement}

\author{Wen-Jing Wei$^{1}$}
\author{Feng-Li Yan$^{1}$}
\email{flyan@hebtu.edu.cn}
\author{Ting Gao$^{2}$}
\email{gaoting@hebtu.edu.cn}

\affiliation {$^1$ College of Physics, Hebei Key Laboratory of Photophysics Research and Application, Hebei Normal University, Shijiazhuang 050024, China\\
$^2$ School of Mathematical Sciences, Hebei Normal University, Shijiazhuang 050024, China}

\begin{abstract}
The elegant joint measurement (EJM) is a highly symmetric orthonormal  basis consisting of partially entangled states for a two-qubit system. The EJM generalizes the Bell-state measurement (BSM) and is parameterized by a factor  $\theta\in[0,\frac{\pi}{2}]$.  Based on the EJM, we investigate  probabilistic quantum teleportation via a general bipartite states as the quantum channel. This probabilistic teleportation  arises from nonunitary quantum evolution, which we address via singular value decomposition and the introduction of controlled unitary gates. We  obtain   the analytical expression of  success probability for this teleportation.  This success probability is symmetric about the entanglement of the quantum channel and the entanglement of the measurement basis. This work demonstrates that standard quantum teleportation can be extended to a teleportation scenario based on the EJM. Unlike conventional teleportation, this scenario can provide the sender of the quantum state with continuously variable input measurement settings and generalizes teleportation to the more general case where a general  bipartite states as a quantum channel.

\textit{Keywords}: {elegant joint measurement; quantum teleportation; probability}
\end{abstract}

\pacs{ 03.67.Mn, 03.65.Ud, 03.67.-a}

\maketitle

\section{Introduction}

Quantum teleportation \cite{PRL70.1895} is the exact reconstruction of an unknown  state of a quantum system at a distant location, with the aid of shared quantum entanglement  and classical communication \cite{RMP81.865,PR474.175,QCQI2010,NP9.641}. This scheme was originally proposed by Bennett et al. \cite{PRL70.1895} and has attracted extensive research interest owing to its secure communication \cite{AP535.2200535}. In the standard quantum teleportation protocol, Alice possesses a qubit in an unknown quantum state and shares a maximally entangled pair of qubits with the receiver, Bob. Alice performs a Bell-state measurement (BSM) \cite{PRA59.3259} on the unknown qubit and her half of the entangled pair, projecting the two qubits onto one of the four Bell states. The measurement outcome is then communicated to Bob through a classical channel using two classical bits. Based on this information, Bob applies the corresponding unitary operation, chosen from the identity and the Pauli operators $X$, $Z$, and $XZ$, to his qubit, thereby reconstructing the original quantum state. Thus, quantum teleportation combines pre-shared entanglement with classical communication to transfer quantum information, while neither transmitting a physical particle nor enabling faster-than-light communication. Quantum teleportation schemes have been extended to many scenarios \cite{PRA68.050302,PRA67.032302,PRA68.022321,PRA66.042326,PRA49.1473,PRL80.869,PRA64.064304,PRA73.042309,PRA70.022329,PRA61.022308,PLA305.12,JOB6.S844,PLA316.297,PRA72.022338,PRA102.012414,PRA108.042620,PRR6.033313,PRL127.080502}. Recent developments have extended its applications from long-distance quantum communication to quantum networks \cite{NRP5.339,NPJ10.88,NC16.10028,PRL132.100801} and distributed quantum computing \cite{N638.383}. In particular, experimental demonstrations of quantum teleportation over deployed optical fiber networks and the implementation of teleported quantum gates \cite{N638.383} between remote quantum processors have highlighted its potential for scalable quantum information processing \cite{PRB94.235446}.

In the conventional quantum teleportation protocol, Alice performs a BSM on the input state and her subsystem of a shared entangled pair, while Bob applies a corresponding unitary operation to recover the original state. The choice of measurement basis plays a crucial role in determining the performance of the teleportation protocol. Beyond the conventional BSM, generalized joint measurements have attracted increasing attention as alternative measurement schemes. In 2019, Gisin introduced a novel two-qubit joint measurement, termed the elegant joint measurement (EJM) \cite{E21.325}, consisting of four mutually orthogonal and equally entangled states with a distinctive tetrahedral symmetry in their single-qubit reduced state. Unlike the conventional BSM, whose basis states are maximally entangled and have maximally mixed reduced states, the EJM basis states are partially entangled, while their reduced Bloch vectors point toward the vertices of a regular tetrahedron. Subsequently, Tavakoli et al. \cite{PRL126.220401} generalized the original EJM to a one-parameter family of symmetric iso-entangled measurement bases, continuously interpolating between the EJM and the BSM. In particular, the original EJM is recovered at parameter $\theta=0$, whereas the BSM is obtained at parameter $\theta=\frac{\pi}{2}$, up to local unitary transformations. This parametrized family provides a unified framework for investigating joint measurements beyond the conventional BSM. The EJM has found applications in various quantum information processing tasks, particularly in quantum networks. For instance, Tavakoli et al. demonstrated that the EJM can generate quantum correlations that violate bilocal Bell inequalities, highlighting its role in revealing network nonlocality beyond conventional BSM \cite{PRL126.220401}. Its experimental implementation has further enabled deterministic entanglement swapping and the demonstration of nonclassical correlations in quantum networks \cite{PRL129.030502}. Beyond entanglement swapping and network nonlocality, the EJM has also been introduced into quantum teleportation protocols. Recently, Ding et al. \cite{PLA527.129991} investigated quantum teleportation based on the EJM and demonstrated that the resulting protocol is probabilistic due to the associated nonunitary transformations, except in the special case equivalent to BSM.

In this paper, we investigate quantum teleportation using a general two-qubit state as the quantum channel. Instead of the conventional BSM, EJM is performed on the unknown qubit and one particle of the entangled pair held by Alice, which serves as a generalization of standard quantum teleportation. Since the EJM is a partially entangled basis, the corresponding transformation performed by Bob is nonunitary, except for the case of $\theta=\frac{\pi}{2}$, which reduces to the conventional BSM up to local unitary transformations. This renders the teleportation probabilistic rather than deterministic. Consequently, we evaluate the success probability of teleporting an arbitrary single qubit state. By employing singular value decomposition (SVD), we decompose the nonunitary evolution into two unitary matrices and a diagonal matrix. This diagonal matrix is then utilized to construct a controlled unitary gate. By introducing an ancillary qubit and subsequently performing a projective measurement, to achieve the state recovery. We derive an analytical expression for the success probability of a quantum teleportation scheme that teleports a single-qubit state via a general two-qubit state and EJM. Our results systematically characterize how the initial resource state and EJM parameters affect the performance of quantum teleportation.

The paper is organized as follows. In Sec. \ref{E2}, we introduce EJM and present its properties. In Sec. \ref{E3}, we describe quantum teleportation based on the EJM. In Sec. \ref{E4}, we describe nonunitary quantum evolution in detail. In Sec. \ref{E5}, we derive an expression for the success probability of a general initial resource state passing through EJM and discuss several special cases. We further established the relationship between the success probability of this quantum teleportation protocol and the entanglement of the initial entangled state and the measurement basis. A summary is given in Sec. \ref{E6}.

\section{the elegant joint measurement}\label{E2}

In this section, we first review the results on the EJM \cite{E21.325,PRL126.220401,PRL129.030502}. The parameterized elegant joint measurement (EJM), characterized by $\theta\in [0,\frac{\pi}{2}]$, is a two-qubit projective measurement defined by four orthonormal basis states $\{|e_{00}\rangle, |e_{01}\rangle, |e_{10}\rangle, |e_{11}\rangle\}$, in the computational basis $\{|00\rangle, |01\rangle, |10\rangle, |11\rangle\}$ they are
\begin{equation}
\begin{aligned}
|e_{00}\rangle=&\frac{1}{2}(\mathrm{e}^{-\frac{\mathrm{i}\pi}{4}}, r_{-}^{\theta}, r_{+}^{\theta}, \mathrm{e}^{-\frac{3\mathrm{i}\pi}{4}})^{\dag},~~|e_{01}\rangle=\frac{1}{2}(\mathrm{e}^{\frac{3\mathrm{i}\pi}{4}}, r_{-}^{\theta}, r_{+}^{\theta}, \mathrm{e}^{\frac{\mathrm{i}\pi}{4}})^{\dag},\\
|e_{10}\rangle=&\frac{1}{2}(\mathrm{e}^{\frac{\mathrm{i}\pi}{4}}, -r_{+}^{\theta}, -r_{-}^{\theta}, \mathrm{e}^{\frac{3\mathrm{i}\pi}{4}})^{\dag},~~|e_{11}\rangle=\frac{1}{2}(\mathrm{e}^{-\frac{3\mathrm{i}\pi}{4}}, -r_{+}^{\theta}, -r_{-}^{\theta}, \mathrm{e}^{-\frac{\mathrm{i}\pi}{4}})^{\dag},\\
\end{aligned}
\end{equation}
where $r_{\pm}^{\theta}=\frac{1\pm \mathrm{e}^{-\mathrm{i}\theta}}{\sqrt{2}}$. These states form a complete orthonormal basis of the two-qubit Hilbert space, satisfying
\begin{equation}
\langle e_i|e_j\rangle=\delta_{ij},~~
\sum_{i}|e_i\rangle\langle e_i|=I_4,~~i,j=00,01,10,11.
\end{equation}

We now turn to some properties of the EJM.

 (i) An important feature of the EJM is that its four basis states possess the same degree of entanglement, although they are not maximally entangled. This property is referred to as iso-entanglement.

(ii) The distinctive geometric structure of the EJM can be characterized by the reduced density matrices of its measurement states. For each basis state, the reduced states are given by
\begin{equation}
(\rho_{A})_{i}=\mathrm{Tr}_B(|e_i\rangle\langle e_i|),~~
(\rho_{B})_{i}=\mathrm{Tr}_A(|e_i\rangle\langle e_i|).
\end{equation}
They can be expressed in the Bloch representation as
\begin{equation}
(\rho_A)_{i}
=\frac{1}{2}\left(I+\boldsymbol r_i\cdot\boldsymbol\sigma\right),
\end{equation}
where $\boldsymbol\sigma=(\sigma_x,\sigma_y,\sigma_z)$ denotes the Pauli operators, $\boldsymbol r_{i}=(x_{i},y_{i},z_{i})$ denotes Bloch vector. In particular, they form two regular tetrahedrons of radius $\frac{\sqrt{3}}{2}\cos\theta$ inside the Bloch sphere, respectively.

(iii) Consequently, all four measurement states have the same concurrence,
\begin{equation}
C(|e_{i}\rangle)=\sqrt{1-\frac{3}{4}\cos^{2}\theta}.
\end{equation}
Thus, the EJM constitutes an orthonormal basis of equally entanglement with a characteristic tetrahedral symmetry in the Bloch sphere.

\section{quantum teleportation based on elegant joint measurement}\label{E3}

In this section, we utilize a bipartite state  as a quantum channel to teleport a single qubit state, i.e., the sender Alice wants to transmit an unknown single qubit state
\begin{equation}
\begin{aligned}
|\psi_{0}\rangle_{1}=a|0\rangle+b|1\rangle,~~|a|^{2}+|b|^{2}=1,
\end{aligned}
\end{equation}
to the receiver Bob by using  a bipartite state
\begin{equation}
\begin{aligned}
|\Psi\rangle_{23}=\alpha|00\rangle+\beta|11\rangle,~~\alpha^{2}+\beta^{2}=1,
\end{aligned}
\end{equation}
 shared by Alice and Bob as the  quantum channel. Here $\alpha$ and $\beta$ are real numbers. Therefore the product state of three qubits is written as
\begin{equation}
\begin{aligned}
|\Phi\rangle_{123}=|\psi_{0}\rangle_{1}\otimes|\Psi\rangle_{23}=a\alpha|000\rangle+a\beta|011\rangle+b\alpha|100\rangle+b\beta|111\rangle,
\end{aligned}
\end{equation}
where the first two qubits (1 and 2) reside in Alice, while the third one resides in Bob. Then the elegant joint measurement, denoted as $|e_{i}\rangle\langle e_{i}|$, $i=00,01,10,11$, is performed by Alice on qubits 1 and 2, with the parameter $\theta$ having been fixed prior to this scenario. If Alice obtains measurement outcome $|e_{00}\rangle$, then Bob's system is in the unnormalized state
\begin{equation}\label{E1}
\begin{aligned}
|\psi_{00}\rangle=a\alpha \mathrm{e}^{-\frac{\mathrm{i}\pi}{4}}|0\rangle+a\beta r_{-}^{\theta}|1\rangle+b\alpha r_{+}^{\theta}|0\rangle+b\beta \mathrm{e}^{-\frac{3\mathrm{i}\pi}{4}}|1\rangle.
\end{aligned}
\end{equation}
Similarly, other measurement results of Alice that yield $|e_{01}\rangle$, $|e_{10}\rangle$, $|e_{11}\rangle$ correspondingly result in the unnormalized quantum states of Bob being respectively
\begin{equation}
\begin{aligned}
|\psi_{01}\rangle=&a\alpha \mathrm{e}^{\frac{3\mathrm{i}\pi}{4}}|0\rangle+a\beta r_{-}^{\theta}|1\rangle+b\alpha r_{+}^{\theta}|0\rangle+b\beta \mathrm{e}^{\frac{\mathrm{i}\pi}{4}}|1\rangle,\\
|\psi_{10}\rangle=&a\alpha \mathrm{e}^{\frac{\mathrm{i}\pi}{4}}|0\rangle-a\beta r_{+}^{\theta}|1\rangle-b\alpha r_{-}^{\theta}|0\rangle+b\beta \mathrm{e}^{\frac{3\mathrm{i}\pi}{4}}|1\rangle,\\
|\psi_{11}\rangle=&a\alpha \mathrm{e}^{-\frac{3\mathrm{i}\pi}{4}}|0\rangle-a\beta r_{+}^{\theta}|1\rangle-b\alpha r_{-}^{\theta}|0\rangle+b\beta \mathrm{e}^{-\frac{\mathrm{i}\pi}{4}}|1\rangle.\\
\end{aligned}
\end{equation}
Of course, the normalization coefficients  $N_{i}=\frac{1}{\sqrt{\langle\psi_{i}|\psi_{i}\rangle}}$ for $i=00,01,10,11$ are  needed   to normalize these states.

Then Alice tells Bob the results of the elegant joint measurement through a classical channel. Based on the results given by Alice, Bob accurately reconstructs the original quantum state.  It is easy to demonstrate that  $A_{i}|\psi_{i}\rangle=|\psi_{0}\rangle$, $i=00,01,10,11$, where
\begin{equation}
\begin{aligned}
A_{00}=&\frac{\sqrt{2}}{3-\mathrm{e}^{-2\mathrm{i}\theta}}\begin{bmatrix} \frac{1+\mathrm{i}}{\alpha} &   \frac{1+\mathrm{e}^{-\mathrm{i}\theta}}{\beta}\\ \frac{1-\mathrm{e}^{-\mathrm{i}\theta}}{\alpha} & \frac{\mathrm{i}-1}{\beta}\end{bmatrix},
A_{01}=\frac{\sqrt{2}}{3-\mathrm{e}^{-2\mathrm{i}\theta}}\begin{bmatrix} \frac{-1-\mathrm{i}}{\alpha} &   \frac{1+\mathrm{e}^{-\mathrm{i}\theta}}{\beta}\\ \frac{1-\mathrm{e}^{-\mathrm{i}\theta}}{\alpha} & \frac{1-\mathrm{i}}{\beta}\end{bmatrix},\\
A_{10}=&\frac{\sqrt{2}}{3-\mathrm{e}^{-2\mathrm{i}\theta}}\begin{bmatrix} \frac{1-\mathrm{i}}{\alpha} &   \frac{-1+\mathrm{e}^{-\mathrm{i}\theta}}{\beta}\\ \frac{-1-\mathrm{e}^{-\mathrm{i}\theta}}{\alpha} & \frac{-\mathrm{i}-1}{\beta}\end{bmatrix},
A_{11}=\frac{\sqrt{2}}{3-\mathrm{e}^{-2\mathrm{i}\theta}}\begin{bmatrix} \frac{\mathrm{i}-1}{\alpha} &   \frac{-1+\mathrm{e}^{-\mathrm{i}\theta}}{\beta}\\ \frac{-1-\mathrm{e}^{-\mathrm{i}\theta}}{\alpha} & \frac{\mathrm{i}+1}{\beta}\end{bmatrix}.\\
\end{aligned}
\end{equation}
This protocol, as a generalization of standard quantum teleportation, can also be employed to transfer an unknown quantum state from Alice  to Bob. However, in generally speaking,  the evolutions involved are nonunitary, i.e. $A_{i}A_{i}^{\dagger}\neq I$, $i=00,01,10,11$.

In quantum information processing, operations are usually represented by unitary transformations, as the dynamics of closed quantum systems respect unitarity. Consequently, implementing these nonunitary evolutions on Bob's qubit becomes a crucial task.

\section{Formulation of nonunitary quantum evolution}\label{E4}

In quantum mechnics, deterministic nonunitary quantum gate cannot be realized. However, probabilistic nonunitary gates can still be implemented by means of an ancillary qubit followed by a projective measurement \cite{IJQI3.633,PRA93.053829}.

In general, a quantum measurement is described by a set of measurement operators \{$M_{m}$\}, satisfying the completeness relation $\sum_{m}M_{m}^{\dagger}M_{m}=I$. If a measurement is performed on a quantum system $|\psi\rangle$, then an outcome $m$ is obtained with probability $p(m)=\langle\psi|M_{m}^{\dagger}M_{m}|\psi\rangle$, and a postmeasurement state $\frac{M_{m}|\psi\rangle}{\sqrt{p(m)}}$ is obtained. According to this formulation, we treat the nonunitary evolution matrix $A_{i}$ by choosing two measurement operators
\begin{equation}
\begin{aligned}
M_{0,i}=c_{i}A_{i},~~M_{1,i}=\sqrt{I-(M_{0,i}^{\dagger}M_{0,i})},
\end{aligned}
\end{equation}
where $c_{i}$ is a complex coefficient. If measurement \{$M_{0,i}, M_{1,i}$\} is performed on Bob's particle, then every nonunitary matrix $A_{i}$ can be expressed as
\begin{equation}
\begin{aligned}
\Omega(|\psi_{i}\rangle\langle\psi_{i}|)=M_{0,i}|\psi_{i}\rangle\langle\psi_{i}|M_{0,i}^{\dagger}
\end{aligned}
\end{equation}
with the success probability
\begin{equation}
\begin{aligned}
p(|\psi_{i}\rangle;c_{i})=\langle\psi_{i}|M_{0,i}^{\dagger}M_{0,i}|\psi_{i}\rangle=|c_{i}|^{2}\langle\psi_{i}|A_{i}^{\dagger}A_{i}|\psi_{i}\rangle.
\end{aligned}
\end{equation}
The postmeasurement state is
\begin{equation}
\begin{aligned}
\frac{M_{0,i}|\psi_{i}\rangle}{\sqrt{p(|\psi_{i}\rangle;c_{i})}}=\frac{c_{i}}{|c_{i}|}\frac{A_{i}|\psi_{i}\rangle}{\sqrt{\langle\psi_{i}|A_{i}^{\dagger}A_{i}|\psi_{i}\rangle}}.
\end{aligned}
\end{equation}
Clearly, the initial state $|\psi_{0}\rangle$ is teleported up to an unobservable global phase factor, but this coefficient $c_{i}$ does not affect the postmeasurement state; rather, it affects the success probability.

We now give a detailed description of the process. We first obtain the singular value decomposition \cite{QCQI2010} of $A_{i}$, i.e.
\begin{equation}
\begin{aligned}
A_{i}=U_{i}D_{i}V_{i},
\end{aligned}
\end{equation}
where $U_{i}$ and $V_{i}$ are unitary matrices and $D_{i}$ is a diagonal matrix. A straightforward calculation shows that
\begin{equation}
\begin{aligned}
A_{i}=&\frac{1}{(\Gamma_{i}^{2}+\Theta_{i})^{\frac{1}{4}}}\begin{bmatrix}
\frac{\sqrt{2}\eta_{i}}{\sqrt{\sqrt{\Gamma_{i}^{2}+\Theta_{i}}+\Gamma_{i}}}
&   -\frac{\sqrt{2}\eta_{i}}{\sqrt{\sqrt{\Gamma_{i}^{2}+\Theta_{i}}-\Gamma_{i}}}       \\
\frac{\sqrt{\sqrt{\Gamma_{i}^{2}+\Theta_{i}}+\Gamma_{i}}}{\sqrt{2}}  & \frac{\sqrt{\sqrt{\Gamma_{i}^{2}+\Theta_{i}}-\Gamma_{i}}}{\sqrt{2}}    \end{bmatrix}
\begin{bmatrix}
(d_{+}^{\theta})_{i}
&   0       \\
0  & (d_{-}^{\theta})_{i}    \end{bmatrix}\\
&\frac{\sqrt{\rho}}{(\Gamma_{i}^{2}+\Theta_{i})^{\frac{1}{4}}}\begin{bmatrix}
\frac{\sqrt{\sqrt{\Gamma_{i}^{2}+\Theta_{i}}+\sigma_{i}}}{2\sqrt{2}\nu_{i}}
&     \frac{1}{\sqrt{2}\sqrt{\sqrt{\Gamma_{i}^{2}+\Theta_{i}}+\sigma_{i}}}     \\
-\frac{\sqrt{\sqrt{\Gamma_{i}^{2}+\Theta_{i}}-\sigma_{i}}}{2\sqrt{2}\nu_{i}}  & \frac{1}{\sqrt{2}\sqrt{\sqrt{\Gamma_{i}^{2}+\Theta_{i}}-\sigma_{i}}}    \end{bmatrix},\\
\end{aligned}
\end{equation}
up to the complex coefficient $\frac{\sqrt{2}}{3-\mathrm{e}^{-2\mathrm{i}\theta}}$, where
\begin{equation}
\begin{aligned}
\Gamma_{00}=&\Gamma_{01}=\frac{-2\cos\theta}{\alpha^{2}\beta^{2}},~~\Gamma_{10}=\Gamma_{11}=\frac{2\cos\theta}{\alpha^{2}\beta^{2}},~~\sigma_{00}=\sigma_{01}=\frac{4\beta^{2}-4\alpha^{2}-2\cos\theta}{\alpha^{2}\beta^{2}},~~\sigma_{10}=\sigma_{11}=\frac{4\beta^{2}-4\alpha^{2}+2\cos\theta}{\alpha^{2}\beta^{2}},\\
\Theta_{00}=&\Theta_{01}=\frac{8[(\alpha^{2}-\beta^{2}+\cos\theta)^{2}+(\alpha^{2}-\beta^{2})^{2}\sin^{2}\theta]}{\alpha^{4}\beta^{4}},~~\Theta_{10}=\Theta_{11}=\frac{8[(\beta^{2}-\alpha^{2}+\cos\theta)^{2}+(\alpha^{2}-\beta^{2})^{2}\sin^{2}\theta]}{\alpha^{4}\beta^{4}},\\
\nu_{00}=&\frac{2(1-\mathrm{i})\cos\theta}{\alpha\beta},~~\nu_{01}=\frac{2(\mathrm{i}-1)\cos\theta}{\alpha\beta},~~\nu_{10}=\frac{2(1+\mathrm{i})\cos\theta}{\alpha\beta},~~\nu_{11}=\frac{-2(1+\mathrm{i})\cos\theta}{\alpha\beta},~~\rho=\frac{32\cos^{2}\theta}{\alpha^{2}\beta^{2}},\\
\eta_{00}=&\frac{(1+\mathrm{i})[(\alpha^{2}-\beta^{2})(\mathrm{i}\sin\theta-1)-\cos\theta]}{\alpha^{2}\beta^{2}},~~\eta_{01}=\frac{(1+\mathrm{i})[(\alpha^{2}-\beta^{2})(1-\mathrm{i}\sin\theta)+\cos\theta]}{\alpha^{2}\beta^{2}},\\
\eta_{10}=&\frac{(\mathrm{i}-1)[(\beta^{2}-\alpha^{2})(\mathrm{i}\sin\theta+1)+\cos\theta]}{\alpha^{2}\beta^{2}},~~\eta_{11}=\frac{(\mathrm{i}-1)[(\alpha^{2}-\beta^{2})(1+\mathrm{i}\sin\theta)-\cos\theta]}{\alpha^{2}\beta^{2}}.\\
\end{aligned}
\end{equation}
The singular value
\begin{equation}
\begin{aligned}
(d_{+}^{\theta})_{00}=(d_{+}^{\theta})_{01}=d_{+}^{\theta}=&\sqrt{\frac{4+(2-4\beta^{2})\cos\theta+\sqrt{2[9-24\beta^{2}+24\beta^{4}+(8-16\beta^{2})\cos\theta+(1+8\beta^{2}-8\beta^{4})\cos2\theta]}}{2\alpha^{2}\beta^{2}}},\\
(d_{-}^{\theta})_{00}=(d_{-}^{\theta})_{01}=d_{-}^{\theta}=&\sqrt{\frac{4+(2-4\beta^{2})\cos\theta- \sqrt{2[9-24\beta^{2}+24\beta^{4}+(8-16\beta^{2})\cos\theta+(1+8\beta^{2}-8\beta^{4})\cos2\theta]}}{2\alpha^{2}\beta^{2}}},\\
(d_{+}^{\theta})_{10}=(d_{+}^{\theta})_{11}=d_{+}^{'\theta}=&\sqrt{\frac{4+(4\beta^{2}-2)\cos\theta+ \sqrt{2[9-24\beta^{2}+24\beta^{4}+(16\beta^{2}-8)\cos\theta+(1+8\beta^{2}-8\beta^{4})\cos2\theta]}}{2\alpha^{2}\beta^{2}}},\\
(d_{-}^{\theta})_{10}=(d_{-}^{\theta})_{11}=d_{-}^{'\theta}=&\sqrt{\frac{4+(4\beta^{2}-2)\cos\theta- \sqrt{2[9-24\beta^{2}+24\beta^{4}+(16\beta^{2}-8)\cos\theta+(1+8\beta^{2}-8\beta^{4})\cos2\theta]}}{2\alpha^{2}\beta^{2}}}.\\
\end{aligned}
\end{equation}

By means of the singular value decomposition, it is readily seen that the first two matrices $A_{00}$ and  $A_{01}$ share a common diagonal matrix $D_{i}\equiv D=\mathrm{diag}(d_{+}^{\theta},d_{-}^{\theta})$, and the latter two matrices $A_{10}$ and  $A_{11}$ likewise share another common diagonal matrix $D_{i}'\equiv D'=\mathrm{diag}(d_{+}^{'\theta},d_{-}^{'\theta})$, both of these diagonal matrices are nonunitary except when $\theta=\frac{\pi}{2}$,~ $\alpha=\beta=\frac{1}{\sqrt{2}}$. Since an arbitrary single qubit unitary operator  can always be written as several rotations and a global phase, then the immediate priority is to understand nonunitary diagonal matrices.

Consider a single qubit gate
\begin{equation}
\begin{aligned}
N(d)=\begin{bmatrix} 1 &   0\\ \mathrm0 & d  \end{bmatrix}, ~~0\leq d\leq1.
\end{aligned}
\end{equation}
With the exception of the identity operator $N(1)=I$, all operators are nonunitary. A special case is $N(0)=\begin{bmatrix} 1 &   0\\ \mathrm0 & 0  \end{bmatrix}$, which represents a projective measurement $P_{0}=|0\rangle\langle0|$ in the computational basis. It is clear that the diagonal matrix $D$ is equivalent to the quantum gate $N(d_{\theta})$ up to a coefficient $d_{+}^{\theta}$, where the continuous variable $d_{\theta}=\frac{d_{-}^{\theta}}{d_{+}^{\theta}}=\sqrt{\frac{4+(2-4\beta^{2})\cos\theta-\sqrt{2[9-24\beta^{2}+24\beta^{4}+(8-16\beta^{2})\cos\theta+(1+8\beta^{2}-8\beta^{4})\cos2\theta]}}{4+(2-4\beta^{2})\cos\theta+ \sqrt{2[9-24\beta^{2}+24\beta^{4}+(8-16\beta^{2})\cos\theta+(1+8\beta^{2}-8\beta^{4})\cos2\theta]}}}$. Clearly, the diagonal matrix $D'$ is equivalent to the quantum gate $N(d_{\theta}')$, and the continuous variable is $d_{\theta}'=\frac{d_{-}^{'\theta}}{d_{+}^{'\theta}}=\sqrt{\frac{4+(4\beta^{2}-2)\cos\theta- \sqrt{2[9-24\beta^{2}+24\beta^{4}+(16\beta^{2}-8)\cos\theta+(1+8\beta^{2}-8\beta^{4})\cos2\theta]}}{4+(4\beta^{2}-2)\cos\theta+\sqrt{2[9-24\beta^{2}+24\beta^{4}+(16\beta^{2}-8)\cos\theta+(1+8\beta^{2}-8\beta^{4})\cos2\theta]}}}$.

Next, with the help of an ancilla qubit $|0\rangle$, the nonunitary gate $N(d_{\theta})$ ($N(d_{\theta}')$) can be described in terms of $N(0)$ and a controlled-$U({d_\theta})$ (controlled-$U({d'_\theta})$) gate (denoted $C_{U(d_{\theta})}$ or $C_{U(d'_{\theta})}$), where
\begin{equation}
\begin{aligned}
U(d_{\theta})=\begin{bmatrix} d_{\theta} &   \sqrt{1-d_{\theta}^{2}}\\ \sqrt{1-d_{\theta}^{2}} & -d_{\theta}  \end{bmatrix},~~U(d'_{\theta})=\begin{bmatrix} d_{\theta}' &   \sqrt{1-d_{\theta}'^{2}}\\ \sqrt{1-d_{\theta}'^{2}} & -d_{\theta}'  \end{bmatrix}
\end{aligned}
\end{equation}
are  unitary gates. For an arbitrary single qubit system $u|0\rangle+v|1\rangle$, if we treat this system as the control qubit and the auxiliary particle as the target qubit, then the equality
\begin{equation}
\begin{aligned}
\left[I\otimes N(0)\right]C_{U(d)}[(u|0\rangle+v|1\rangle)|0\rangle]\equiv N(d)(u|0\rangle+v|1\rangle)|0\rangle
\end{aligned}
\end{equation}
holds \cite{PLA527.129991}. At this point, we can implement nonunitary diagonal matrices $D (D')$ and nonunitary evolution matrices $A_{i}$ probabilistically.

\section{the probability of quantum teleportation protocol}\label{E5}

In the process of understanding single qubit nonunitary gates, we adopt the method of applying projective measurements to the auxiliary system. Then the auxiliary particle will probabilistically yield $|0\rangle$ or $|1\rangle$ in the computational basis. The success probability of this protocol corresponds to the outcome of obtaining $|0\rangle$. Therefore, for an arbitrary normalized state $u|0\rangle+v|1\rangle$, the success probability of the nonunitary gate $N(d_{\theta})$ is $p=|u|^{2}+|d_{\theta}|^{2}|v|^{2}$ \cite{PLA527.129991}. Since unitary operators preserve the inner product between state vectors, the success probability of the evolution matrix $A_{i}$ is given by
\begin{equation}
\begin{aligned}
p(|\psi_{i}\rangle)=\|\left[I\otimes N(0)\right]C_{U(d_{\theta})_{i}}[(V_{i}N_{i}|\psi_{i}\rangle)|0\rangle]\|^{2}=1-4N_{i}^{2}\frac{\sqrt{\Gamma_{i}^{2}+\Theta_{i}}|r_{i}|^{2}}{(d_{+}^{\theta})_{i}^{2}},
\end{aligned}
\end{equation}
where we take $V_{i}\langle e_{i}|\Phi\rangle_{123}=q_{i}|0\rangle+r_{i}|1\rangle$. As an example, suppose Alice performs  a measurement on her qubits 1 and 2 and obtains $|e_{00}\rangle$ , yielding Bob's qubit 3 in the state of Eq.(\ref{E1}). Once Bob knows Alice's measurement outcome, he can rapidly restore the original state by means of unitary transformations $U_{00}$, $V_{00}$ acting on qubit 3 and the $C_{U(d_{\theta})}$ implemented through a projective measurement on an ancillary qubit, i.e.
\begin{equation}
\begin{aligned}
\frac{[U_{00}\otimes I][I\otimes N(0)]C_{U(d_{\theta})}[(V_{00}N_{00}|\psi_{00}\rangle)|0\rangle]}{\|[U_{00}\otimes I]\left[I\otimes N(0)\right]C_{U(d_{\theta})}[(V_{00}^{\dagger}N_{00}|\psi_{00}\rangle)|0\rangle]\|^{2}}=|\psi_{0}\rangle,
\end{aligned}
\end{equation}
with the success probability
\begin{equation}
\begin{aligned}
p(|\psi_{00}\rangle)=1-
4N_{00}^{2}\frac{\sqrt{\Gamma_{00}^{2}+\Theta_{00}}|r_{00}|^{2}}{(d_{+}^{\theta})^{2}},\\
\end{aligned}
\end{equation}
where
\begin{equation}
\begin{aligned}
N_{00}^{2}=&\frac{1}{\langle\psi_{00}|\psi_{00}\rangle}=\frac{4}{\{1-|a|^{2}\beta^{2}\cos\theta+|b|^{2}\alpha^{2}\cos\theta+\mathrm{Re}[(1+i)[\alpha^{2}(1+\mathrm{e}^{-\mathrm{i}\theta})+\beta^{2}(\mathrm{e}^{\mathrm{i}\theta}-1)]]\}},\\
|r_{00}|^{2}=&\frac{1}{2\sqrt{\Gamma_{00}^{2}+\Theta_{00}}}\Big\{|s_{00}|^{2}(\sqrt{\Gamma_{00}^{2}+\Theta_{00}}-\sigma_{00})-2s_{00}t_{00}^{\ast}\nu_{00}^{\ast}-2s_{00}^{\ast}t_{00}\nu_{00}+\frac{\rho|t_{00}|^{2}}{\sqrt{\Gamma_{00}^{2}+\Theta_{00}}-\sigma_{00}}\Big\},\\
\end{aligned}
\end{equation}
where
\begin{equation}
\begin{aligned}
s_{00}=&\frac{1}{2}(a\alpha\mathrm{e}^{-\frac{\mathrm{i}\pi}{4}}+b\alpha r_{+}^{\theta}),~~t_{00}=\frac{1}{2}(a\beta r_{-}^{\theta}+b\beta\mathrm{e}^{-\frac{3\mathrm{i}\pi}{4}}).\\
\end{aligned}
\end{equation}

A straightforward probability argument in the elegant basis measurement shows that $|e_{i}\rangle$ is obtained with probability $p_{i}=\langle\Phi|_{123}[(|e_{i}\rangle\langle e_{i}|)_{12}\otimes I_{3}]|\Phi\rangle_{123}=\frac{1}{4N_{i}^{2}}$. Accounting for the corresponding success probability of $A_{i}$, we calculate the probability of teleporting a single qubit state via elegant joint measurement as
\begin{equation}
\begin{aligned}
P=&\sum_{i}p_{i}p(|\psi_{i}\rangle)\\
=&1-\sum_{i=00}^{11}\frac{\sqrt{\Gamma_{i}^{2}+\Theta_{i}}|r_{i}|^{2}}{(d_{+}^{\theta})_{i}^{2}}\\
=&1-\frac{1}{8}\{\sqrt{2[9-24\beta^{2}+24\beta^{4}+(8-16\beta^{2})\cos\theta+(1+8\beta^{2}-8\beta^{4})\cos2\theta]}\\
&+\sqrt{2[9-24\beta^{2}+24\beta^{4}+(16\beta^{2}-8)\cos\theta+(1+8\beta^{2}-8\beta^{4})\cos2\theta]}\}.
\end{aligned}
\end{equation}
We note the following special cases. When $\theta=\frac{\pi}{2}$, the measurement is equivalent to the Bell state measurement up to local unitary transformations. Furthermore, when $\beta=\frac{1}{\sqrt{2}}$, the shared state reduces to maximally entangled state. So the success probability of teleportation under this standard teleportation protocol is equal to 1. In all other cases, the teleportation probability varies with the parameters $\theta$ and $\beta$. Table \ref{T1} lists several maximal success probabilities under different scenarios.
\begin{table}[htbp]
\centering
\caption{The maximal success probabilities under different cases.}
\begin{tabular}{ccc}
\hline\hline
~~~~~~$\beta$~~~~~~ & ~~~~~~$\theta$~~~~~~ & ~~~~~~$P$~~~~~~ \\
\hline
$1/\sqrt{3}$ & $\pi/2$ & $0.667$ \\
$1/\sqrt{3}$ & $\pi/3$ & $0.492$ \\
$1/2$ & $\pi/4$ & $0.293$ \\
$1/2$ & $\pi/2$ & $0.5$ \\
$1/\sqrt{2}$ & $\pi/2$ & $1$ \\
\hline\hline
\end{tabular}
\label{T1}
\end{table}

\begin{figure}[h]
 \centering
\includegraphics[width=0.4\textwidth]{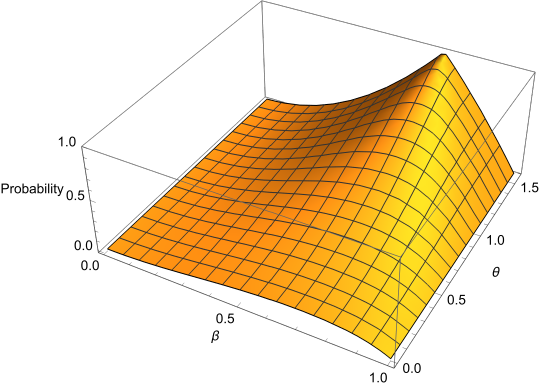}
  \caption{Evolution of the teleportation probability as a function of the parameters $\theta$ and $\beta$.}
\label{Pro1}
\end{figure}

Next, we plot the teleportation probability as a function of the parameters $\theta$ and $\beta$, which is shown in Fig.\ref{Pro1}. In this figure, we can clearly see that the extremum generally occurs at the boundary of $\theta$, i.e., $\theta=\frac{\pi}{2}$, and the maximal point can be clearly identified. When we fix the measurement angle $\theta$, we find that the probability $P$ first increase and then decreases as the channel parameter $\beta$ increases.

Thus, the analytical expression obtained for the success probability of this teleportation protocol can provide a theoretical-computational basis for both theoretical and experimental studies. It endows the sender with continuously variable input settings and extends quantum teleportation to the most general case. Specifically, the numerical value of the success probability can be obtained simply by specifying specific values of $\beta$ and $\theta$.

\begin{figure}[h]
 \centering
\includegraphics[width=0.4\textwidth]{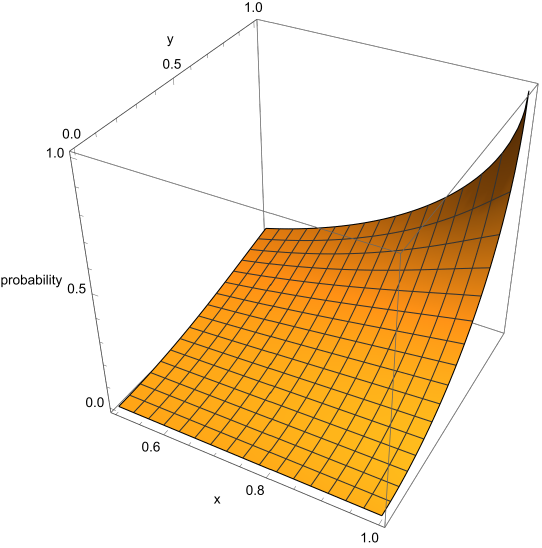}
  \caption{Effect of the entanglement of the initial resource state and that of the EJM on the success probability.}
\label{Pro2}
\end{figure}

To further investigate the success probability, we now shift our focus to its relationship with the initial resource state and the measurement. Specifically, we express the success probability in terms of the concurrences of the initial entangled state and the EJM. Let
\begin{equation}
\begin{aligned}
x=C(|e_{i}\rangle)=\sqrt{1-\frac{3}{4}\cos^{2}\theta},~~y=C(|\Psi\rangle_{23})=2\alpha\beta=2\beta\sqrt{1-\beta^{2}},\\
\end{aligned}
\end{equation}
then the success probability
\begin{equation}
\begin{aligned}
P=1-\frac{1}{6}[\sqrt{12-3y^{2}+6\sqrt{3-3x^{2}}\sqrt{1-y^{2}}-3x^{2}(1+2y^{2})}+\sqrt{12-3y^{2}-6\sqrt{3-3x^{2}}\sqrt{1-y^{2}}-3x^{2}(1+2y^{2})}],
\end{aligned}
\end{equation}
where $x\in[\frac{1}{2},1]$, $y\in[0,1]$. Fig.\ref{Pro2} illustrates the effect of the entanglement of the initial resource state and that of the EJM on the success probability. It is clear that when both the initial entangled state and the EJM have concurrence equal to 1, the corresponding success probability is 1, which corresponds exactly to the standard quantum teleportation protocol.

Clearly, the influence of the entanglement of the initial resource state on the success probability is symmetric to that of the EJM; that is, a given success probability corresponds to two scenarios. Several such scenarios are presented in Table \ref{T2}.
\begin{table}[htbp]
\centering
\caption{The maximal success probabilities under the exchange invariance of the concurrence of the initial resource state and that of the EJM..}
\begin{tabular}{ccc}
\hline\hline
~~~~~~$x$~~~~~~ & ~~~~~~$y$~~~~~~ & ~~~~~~$P$~~~~~~ \\
\hline
$0.6$ & $0.9$ & $0.169$ \\
$0.9$ & $0.6$ & $0.169$ \\
$0.8$ & $0.95$ & $0.364$ \\
$0.95$ & $0.8$ & $0.364$ \\
$0.95$ & $0.968$ & $0.624$ \\
$0.968$ & $0.95$ & $0.624$ \\
\hline\hline
\end{tabular}
\label{T2}
\end{table}
We call this property the exchange invariance of the concurrence of the initial resource state and that of the EJM.
\section{Conclusion}\label{E6}

In summary, we have extended a probabilistic quantum teleportation protocol by employing a general two-qubit state as the quantum channel and using a single-parameter EJM in place of the conventional Bell measurement. Motivated by the idea that the novel joint measurements can enable teleportation with a general two-qubit state as the quantum channel, we adopt this new type of joint measurement to extend the protocol to the general quantum teleportation scenario. It is therefore clear that the performance of this quantum teleportation protocol is affected by the coefficients $\beta$ of the general two-qubit state and by the EJM parameter $\theta$. Since we employed partially entangled measurements, the recovery operation on Bob's side is nonunitary. To address this issue, we adopted a probabilistic nonunitary gate approach. This probabilistic nonunitary gate consists of two single-qubit unitary gates and one controlled unitary gate, assisted by an auxiliary particle, followed by a projective measurement. Because this is a probabilistic teleportation scenario, we derived an analytical expression for the success probability of the teleportation protocol. It is easy to see that the success probability depends on $\beta$ and $\theta$, and the maximum probability of 1 occurs when $\beta=\frac{1}{\sqrt{2}}$ and $\theta=\frac{\pi}{2}$. This teleportation protocol incorporates the effects of many different quantum channels and different measurement bases on the success probability, which provides the sender of quantum states with a continuously tunable input device and extends quantum teleportation to the most general case. This provides a basis for calculating the success probability of teleportation in both theory and experiment. Conceptually, our teleportation scheme goes beyond the standard quantum teleportation protocol, since the latter is included in the present scenario and can be directly verified by setting $\beta=\frac{1}{\sqrt{2}}$ and $\theta=\frac{\pi}{2}$. Moreover, all BSM-based teleportation scenarios can be extended to the EJM. It may provide a new approach for conditional teleportation with multipartite measurement setups and for quantum communication networks \cite{PRL112.180501,RMP86.419,EL111.40001}. Finally, the maximum success probability of quantum teleportation is found to be symmetric under exchange of the concurrences of the initial entangled state and the EJM. This property is termed the exchange invariance of the two concurrences with respect to the success probability $P$.

\begin{acknowledgements}
This work was supported by
the National Natural Science Foundation of China under Grant No. 62271189.
\end{acknowledgements}

\end{document}